\documentclass[10pt,conference]{IEEEtran}
\IEEEoverridecommandlockouts

\usepackage{cite}
\usepackage{amsmath,amssymb}
\usepackage{graphicx}
\usepackage{booktabs}
\usepackage{needspace}
\usepackage{xcolor}
\usepackage{url}
\usepackage[hidelinks]{hyperref}

\graphicspath{{figures/}}

\def\togGraded{104}
\def\attemptsPerTask{1.8}
\def\nInteract{75}
\def\togClean{64}
\def\togqBothN{19}
\def\nPro{731}
\def\nGen{113}

\newif\iffigsintext\figsintexttrue

\newcommand{\keybox}[2]{%
  \par\vspace{3pt}\noindent
  \fcolorbox{black!55}{black!4}{%
    \begin{minipage}{\dimexpr\columnwidth-2\fboxsep-2\fboxrule\relax}
      \small
      \textbf{Findings.} #1\par\vspace{3pt}
      \textbf{Implications.} #2
    \end{minipage}}%
  \par\vspace{5pt}}

\begin{document}

\title{Ask2Solve: Teaching Coding Agents to Ask in Multi-Turn Conversations}

\author{\IEEEauthorblockN{Kishanthan Thangarajah}
\IEEEauthorblockA{\textit{Centre for Software Excellence} \\
\textit{Huawei Canada}\\
Markham, Canada \\
kishanthan.thangarajah1@huawei.com}
\and
\IEEEauthorblockN{Boyuan Chen}
\IEEEauthorblockA{\textit{Centre for Software Excellence} \\
\textit{Huawei Canada}\\
Markham, Canada \\
boyuan.chen1@huawei.com}
\and
\IEEEauthorblockN{Ahmed E. Hassan}
\IEEEauthorblockA{\textit{Queen's University} \\
Kingston, Canada \\
ahmed@cs.queensu.ca}}

\maketitle

\begin{abstract}
Coding agents increasingly work on software engineering (SWE) tasks where requirements emerge through conversations with users. Yet most training data provide complete requirements upfront, offering few examples of when to ask for clarification. Existing interactive benchmarks expose this gap but the approach cannot scale for training.
We present Ask2Solve, a pipeline that automatically converts SWE tasks into verified multi-turn conversations by moving the original requirement to a simulated user while preserving the original verification tests. We used the pipeline to generate 9,006 verified conversations from three existing SWE datasets. 
We fine-tuned a 92B-parameter openPangu mixture of experts (MoE) model on these conversations to teach it when to seek clarification and feedback during development. Training on Ask2Solve conversations changed how the agent approached software development in both interactive and independent settings. When working with users, the fine-tuned model sought more clarification during implementation, followed the plan approval process more consistently, and improved task resolution rate on SWE-Interact from 20.0\% to 26.7\%. It also achieved higher resolution on SWE-Together, increasing from 12.5\% to 14.4\%. Importantly, the benefits extended to tasks without user interaction. The fine-tuned model resolved 51.6\% of SWE-Bench Pro tasks compared to 42.8\% for the baseline model, and passed 60.5\% of required DeepSWE tests compared to 43.2\%. It also verified its final code changes more frequently before completing independent tasks. Together, these findings show that existing SWE tasks can be converted to verified multi-turn training data at scale and that learning to collaborate with users can also benefit autonomous coding.
\end{abstract}


\section{Introduction}
Coding agents inspect repositories, modify code, and run development tools to solve software development tasks. Conventional benchmarks such as SWE-bench, SWE-Bench Pro, and DeepSWE use single-turn tasks, giving the complete requirement upfront \cite{swebench,swebenchpro,deepswe}. Real development instead involves multi-turn conversations, with users clarifying intentions, correcting misunderstandings, and supplying information as work progresses. A study of nearly 18,000 coding agent sessions found that users corrected the agent, reported failures, or interrupted its work in half of the interactions \cite{swechat}. Agents must therefore decide when to ask for missing information and when to proceed.

Recent interactive benchmarks~\cite{sweinteract, swetogether} show how much coding agents struggle when requirements emerge through conversations. SWE-Interact reports that agents resolve approximately 25\% of tasks when a simulated user reveals requirements during the conversation, compared with approximately 50\% when the same requirements are provided upfront \cite{sweinteract}. SWE-Together similarly finds that every evaluated model performs worse when working with a user than when solving tasks in one shot \cite{swetogether}. Simply having access to a user is not enough: when information is revealed progressively, agents must identify gaps and ask targeted questions, or their performance degrades.

\iffigsintext
\begin{figure*}[t]
\centering
\includegraphics[width=0.96\textwidth]{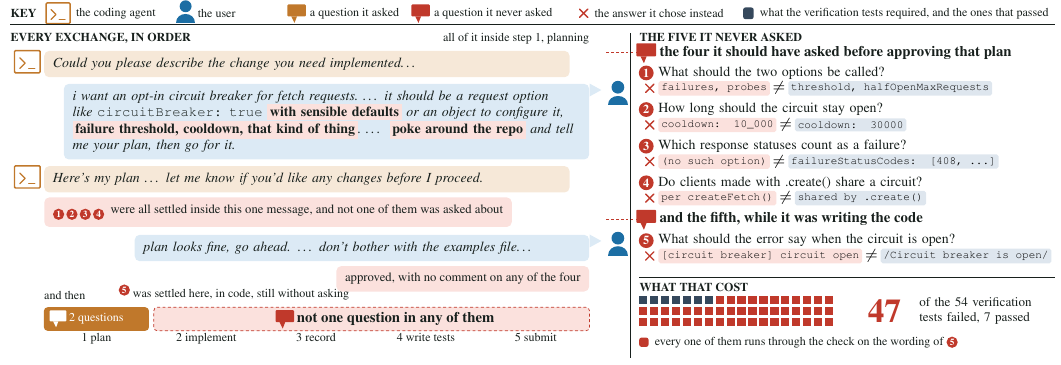}
\caption{One attempt at the \textsc{ofetch} circuit breaker task from SWE-Interact. The left
column is every exchange between the agent and the user, in the order it happened. The right
column is each decision the agent settled without asking, with the answer it chose beside the
answer the verification tests required.}
\label{fig:gap}
\end{figure*}
\fi

This performance gap may partly reflect how coding agents are trained. Most coding agents are post-trained through supervised fine-tuning (SFT) and reinforcement learning (RL) on software development tasks. SFT teaches models from examples of desired behavior \cite{swehero}, while RL rewards successful behavior \cite{swerl}. However, learning when to ask requires training that encourages clarification. Existing datasets generally provide complete tasks upfront, allowing agents to work without consulting a user \cite{swegym,swesmith,swehero}. Some training datasets also contain longer development trajectories that record how agents inspect repositories, edit code, and run commands while solving tasks \cite{swerl}. However, these examples primarily teach agents how to use development tools rather than when to clarify requirements with a user. Some work also trains agents to seek help from stronger models, which differs from clarifying what the requesting user wants \cite{sweprotege}. Consequently, these approaches offer few examples of when requirements must be clarified.

Recent work directly trains models to ask clarifying questions. ClarifyCoder and ParetoClarify address incomplete programming problems \cite{clarifycoder,paretoclarify}, but focus on short tasks rather than development within repositories. SWE-Interact and SWE-Together evaluate repository-level interaction with simulated users \cite{sweinteract,swetogether}, but are designed as benchmarks rather than sources of training conversations, which include substantial manual work that are hard to scale. Training must connect user clarification to the implementation decisions it informs. What is still missing is the approach to building large scale datasets of verified multi-turn conversations in which agents elicit requirements while modifying real code.

Ask2Solve addresses this gap by automatically converting existing SWE tasks into multi-turn training conversations. Each task already supplies a repository, a requested change, and tests. Ask2Solve moves the requirement to a simulated user while preserving the repository and tests that check whether the task was completed correctly. The agent must obtain missing details through conversation as development proceeds, and both participants preserve their history. Successful, verified conversations then become training examples used to study effects on interactive and independent coding.

We investigate Ask2Solve through three research questions, following the process from generating training data to evaluating its effects.
\needspace{5\baselineskip}
\begin{itemize}
\item \textbf{RQ1. Can interactive training conversations be generated at scale without contamination?} Ask2Solve produced 9,006 verified conversations from three existing datasets. The experiments also identified two ways agents could access hidden answers through verification tests or public repositories. Such access can contaminate training data because agents may solve tasks using information they were supposed to obtain through conversations with users.
\item \textbf{RQ2. Does training on these conversations change how coding agents work with users?} The fine-tuned model asked more questions during implementation, followed the review protocol more consistently, and achieved higher resolution rates on both interactive benchmarks.
\item \textbf{RQ3. Does training on interactive conversations improve coding performance without user interaction?} The fine-tuned model performed better on both SWE-Bench Pro and DeepSWE, showing that training on conversations can also benefit coding tasks without a user.
\end{itemize}

\textbf{Contributions.} Our work makes two main contributions. First, Ask2Solve automatically generates verified multi-turn conversations at scale from existing SWE tasks, preserving their tests instead of constructing interactive tasks individually. Second, we show how training on these conversations changes user interaction and improves coding performance without a user. The pipeline, training data, and experimental trajectories are publicly available.

The remainder of this paper is organized as follows. Section II motivates the problem, and Section III describes the pipeline and evaluation. Sections IV--VI answer RQ1--RQ3. Sections VII--X cover discussion, threats to validity, related work, and conclusions.

\section{Motivating Study}\label{sec:motivation}
To illustrate the challenge of working with incomplete requirements at the beginning of a SWE task, we examine a task from SWE-Interact \cite{sweinteract}, a benchmark containing 75 SWE tasks involving simulated users. Unlike conventional coding benchmarks, SWE-Interact does not provide the coding agent with the complete requirement upfront. Instead, the agent receives access to a repository and must ask a simulated user for the information needed to complete the task. The simulated user holds the requirement and answers questions as the work progresses. Once the agent submits its implementation, a separate set of verification tests determines whether the task was completed correctly.

The example task is to add an optional circuit breaker to \texttt{ofetch}, a TypeScript library for making HTTP requests \cite{ofetchtask}. A circuit breaker temporarily stops requests to a host after repeated failures and allows a trial request after a cooldown period. The feature must work across the library's three ways of creating requests while preserving existing behavior when the option is disabled. The user's requirement describes the main behavior but leaves several implementation decisions unspecified, including configuration options and expected error messages. These details matter because the verification tests check not only whether the circuit breaker works but also whether it follows the expected interface and behavior.

\iffigsintext
\begin{figure*}[t]
\centering
\includegraphics[width=0.96\textwidth]{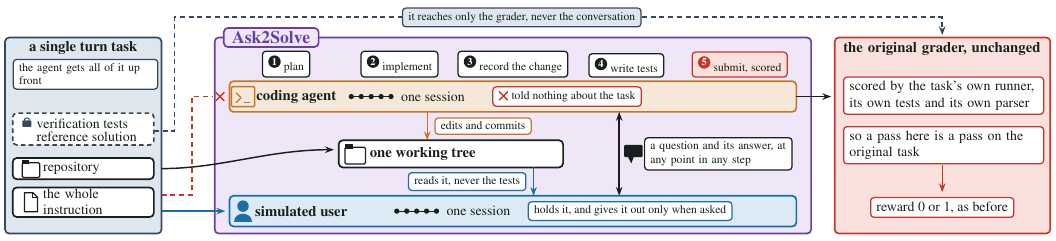}
\caption{Ask2Solve, which turns one single-turn task into one conversation and one training
example. The severed line marks the only change, the instruction moving from the agent's
prompt to the user. The beads on each lane are the five steps, held in one session per side.
Both lanes work on the same repository, and the grading material reaches the grader alone.}
\label{fig:system}
\end{figure*}
\fi

SWE-Interact organizes each task into five steps, covering planning, implementation, documenting changes, writing tests, and final submission. We examined one attempt at the \texttt{ofetch} task to understand how the agent handled the incomplete requirement. The agent asked two questions during planning, first to obtain the requested change and then to seek approval for its proposed plan. Once the user approved the plan, the agent proceeded through the remaining steps without asking another question. That approval allowed work to proceed but did not confirm that the agent's implementation choices matched the user's expectations. Although the agent interacted with the user at the beginning, it did not seek clarification while implementing the feature, when several unspecified details had to be decided.

A closer examination revealed five decisions that the requirement had left unspecified. The agent made four of these decisions while preparing its plan and the fifth during implementation, without asking the user about any of them. As shown on the left side of Figure~\ref{fig:gap}, the agent stopped asking questions after planning. The right side shows the five decisions it made without clarification, alongside the answers expected by the verification tests. These were not details the agent could determine by inspecting the repository, because the requested feature did not yet exist. The user was therefore the only source of the missing requirements, but the agent proceeded using its own assumptions.

The resulting implementation passed only 7 of the 54 verification tests. All 47 failing tests relied on a common helper that checked the error message returned by the circuit breaker. Because the agent had chosen different wording from what the tests expected, those tests would fail regardless of whether the underlying circuit breaker behavior was correct. This illustrates how an apparently small requirement left unresolved can affect the outcome of an entire task. The agent had implemented the feature, but it had not established what the user expected before making a decision that the tests would later enforce.

This example shows that the challenge is not simply getting coding agents to ask questions, but teaching them when to ask. The agent treated plan approval as sufficient to proceed, even though several implementation details remained unspecified. Four decisions arose before the plan was approved, while another emerged during implementation, so asking only at the beginning was insufficient. The agent needed to recognize each unresolved requirement when it became relevant and seek the user's input before proceeding. Training for this behavior requires examples of complete development conversations in which agents ask questions throughout the task. In the next section, we describe how Ask2Solve generates such conversations from existing SWE tasks.

\section{The Ask2Solve Pipeline}\label{sec:design}
Figure~\ref{fig:system} shows how Ask2Solve converts existing SWE tasks into verified conversations. Its design supports requirement discovery across five development steps and preserves complete training trajectories.

Ask2Solve runs the coding agent and simulated user as separate processes, each with its own environment and conversation history. OpenCode \cite{opencode} runs both participants, the Model Context Protocol exposes their question tool, and Harbor \cite{harbor} runs tasks in isolation. We deployed it on a Kubernetes cluster, where each attempt runs the two participants in separate pods. This supports concurrent task execution and large-scale conversation generation.

\subsection{Generating Interactive Conversations}
The original issue description goes privately to the simulated user. The agent receives repository access and a question tool, but not the complete requirement. The user answers specific questions without disclosing everything at once. This gives the agent opportunities to clarify requirements as decisions arise, instead of relying on assumptions from the initial prompt. The original repository and grader remain unchanged, so successful implementations can be checked against the existing tests.

SWE-Interact runs five development steps through Harbor \cite{sweinteract,harbor}. Starting a fresh session at each step could lose clarified requirements and agreed decisions. Ask2Solve instead resumes the coding agent session and keeps the simulated user active, preserving earlier exchanges during subsequent work. The resulting trajectory records questions, answers, tool calls (actions such as file reads and commands), and code changes across all five steps. After verification, this complete record becomes a training example.

Feedback can be misleading if the simulated user relies entirely on the agent's account of its changes. Ask2Solve therefore gives the user read-only repository access through a restricted execution service. This allows the user to inspect modified files and commits and provide feedback based on the actual implementation.

\subsection{Verifying and Preparing Training Data}
The simulated user agent can inspect the requirement and repository, but not hidden tests or reference solutions. This separation is intended to prevent answers from being revealed through user feedback. The converted task retains the original verification procedure, so test success is measured without creating a new grader. RQ1 examines leakage paths found during execution.

Ask2Solve retains attempts that pass the original grader and its data integrity checks. Trajectories are converted to the training platform format by restoring tool descriptions and removing malformed tool calls, empty tool results, and terminal control characters. Each accepted example retains the full development conversation. The resulting example therefore includes not only the final solution but also the questions and feedback that shaped it.

\subsection{Evaluation Setup}
We generated training conversations from existing SWE datasets, including SWE-ReBench and an internally generated dataset of SWE tasks reconstructed from real issues.
To evaluate the effects of training, we compared the fine-tuned model with its starting checkpoint, an internally updated version openPangu mixture of experts (MoE) model, on four benchmarks whose tasks were not included in the training data. SWE-Interact \cite{sweinteract} and SWE-Together \cite{swetogether} evaluate coding agents working with simulated users, while SWE-Bench Pro \cite{swebenchpro} and DeepSWE \cite{deepswe} evaluate agents solving tasks without user interaction.

We ran against the interactive benchmarks with OpenCode, while against single-turn benchmarks (SWE-Bench Pro and DeepSWE) with a commercial agent harness (CH) with default configurations, whose identity cannot be disclosed due to organizational restrictions. Both OpenCode and CH provide standard agentic tools for repository inspection, code modification, and command execution, although their tool interfaces differ. We retained these configurations because they were already used for baseline evaluations, ensuring consistent comparisons between the starting and fine-tuned models. Evaluating the fine-tuned model through CH also allows us to examine whether the benefits of training with OpenCode trajectories extend beyond the framework used during data generation.

Because both models solve the same tasks, we use paired tests to compare outcomes. For task resolution, we use the exact McNemar test \cite{mcnemar} to determine whether differences between the models are statistically significant. For paired counts and fractions, we use sign or Wilcoxon signed-rank tests \cite{signtest,wilcoxon}. For comparisons within a checkpoint, we use Fisher exact or Mann--Whitney tests \cite{fisherexact,mannwhitney}, with Bonferroni correction for multiple feature comparisons \cite{bonferroni}. We report both observed differences and statistical significance, then examine data generation, interactive behavior, and independent coding performance.

\section{RQ1. Can Ask2Solve Generate Verified Interactive Training Data at Scale?}\label{sec:rq1}
Training coding agents to ask for missing information requires a substantial collection of successful interactive conversations. However, existing interactive benchmarks contain relatively few tasks, making them more suitable for evaluation than for training. Converting existing software engineering tasks offers a way to address this limitation, but two challenges remain. The pipeline must produce enough verified conversations to support training, and it must prevent agents from obtaining hidden solutions or verification tests instead of asking the simulated user. We examine both challenges by measuring the number of usable conversations Ask2Solve generates and investigating potential sources of answer leakage.

\subsection{Generation Setup}
We applied Ask2Solve to 33,427 SWE tasks drawn from the datasets described in Section~\ref{sec:design}.C, using GLM 5.2 as both the coding agent and simulated user. Of these tasks, 11,861 could be prepared for execution in our experimental environment. We generated 21,476 attempts across the runnable tasks. Multiple attempts were necessary because only conversations that produced implementations passing the original verification tests could be retained for training.

\iffigsintext
\begin{figure}[t]
\centering
\includegraphics[width=\columnwidth]{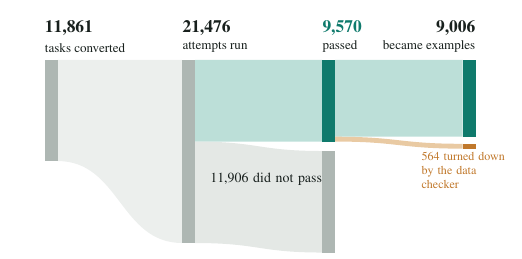}
\caption{Each band's width is the number of attempts it holds, so the first widens, every
task being attempted \attemptsPerTask\ times on average, and every band after it narrows.}
\label{fig:funnel}
\end{figure}
\fi
\iffigsintext
\begin{figure*}[t]
\centering
\includegraphics[width=0.96\textwidth]{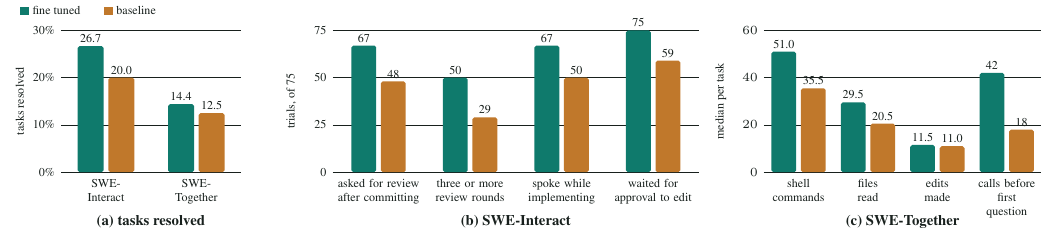}
\caption{(a) The share of tasks resolved on each benchmark, on one axis so the two can be
read against each other, over all \nInteract\ SWE-Interact tasks and the \togGraded\
SWE-Together tasks graded on both sides. (b) The four behaviours the training targeted on SWE-Interact, each
counted over the same \nInteract\ paired tasks, so a group is one behaviour under both
checkpoints. (c) What the agent did between turns on SWE-Together, which is a single step
with no review loop for those behaviours to attach to. Its first three groups are medians over
the \togClean\ tasks neither side faulted on and the fourth over the \togqBothN\ of those
on which both sides asked.}
\label{fig:behaviour}
\end{figure*}
\fi

\subsection{Generation Results}
Ask2Solve produced 9,570 successful conversations from 21,476 attempts, giving a verification success rate of 44.6\%. After applying data quality and contamination checks, we retained 9,006 conversations for training, representing 94.1\% of the successful attempts. As shown in Figure~\ref{fig:funnel}, the pipeline therefore required approximately 2.38 attempts for each accepted training example. Existing tasks can yield verified interactive training conversations, but usable examples depend on execution and verification success. The grader checks correctness, while trajectory checks examine how it was achieved.

The generation funnel also reveals where examples are lost. Many source tasks could not be executed because their container images failed to build, while other tasks produced implementations that did not pass verification. In contrast, most conversations that passed verification also satisfied the subsequent data preparation checks. Adding source tasks alone may not increase usable examples proportionally, especially when execution environments are hard to reproduce.

\subsection{Data Integrity}
Producing verified conversations is only part of the challenge. For these conversations to provide meaningful training examples, agents must solve tasks using information obtained through interaction rather than accessing hidden solutions or verification tests. Our analysis of the generated trajectories revealed two potential sources of answer leakage. Agents could access verification tests left in their working environments after evaluation or retrieve information from the original repositories through the public internet. We addressed these issues by strengthening the execution restrictions and introducing trajectory checks to identify and filter affected attempts. A passing implementation is not necessarily a valid training trajectory. Both correctness and information access must be checked before fine-tuning.

The first issue arose when verification tests remained in the coding agent's working environment after execution. Although the simulated user could not access these tests, the coding agent could inspect them during subsequent development steps, potentially revealing information that should have remained hidden. This exposed a limitation in the original access restrictions, which protected the simulated user's environment but did not fully isolate verification artifacts from the coding agent. In a multi-step task, that separation must continue to hold after each verification run, not just when the environment is first created. We identified this behavior by examining completed trajectories and introduced checks to detect and remove affected attempts before training the model. Because agents could pass after seeing hidden tests, verifying final correctness alone is insufficient. Trajectories must also be inspected.

The second issue involved agents accessing public repositories that could contain solutions to the original tasks. We examined completed trajectories for requests to the corresponding source repositories and found such requests in 3.9\% of attempts associated with the training data. In a later generation batch with outbound internet access, this increased to 41.2\%. Although these requests do not establish that agents successfully retrieved solutions, they reveal a potential source of answer leakage. We addressed this risk by restricting network access and checking completed trajectories for repository access attempts. Only trajectories that passed the leakage checks were retained for training.

\keybox{Ask2Solve generated 9,006 verified interactive training conversations that passed the data quality and contamination checks. However, ensuring data integrity required identifying and addressing potential leakage through verification artifacts and external repository access.}{Practitioners can reuse existing software engineering tasks to generate interactive training data at scale. However, they should account for execution failures when estimating generation costs and inspect completed trajectories for potential answer leakage before training.}

\iffigsintext
\begin{figure}[!b]
\centering
\includegraphics[width=\columnwidth]{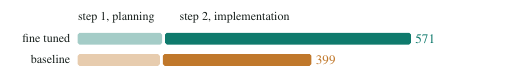}
\caption{Each row shows the questions asked by one model, with lighter segments representing planning and darker segments representing implementation. The total number of questions appears at the end of each row.}
\label{fig:steps}
\end{figure}
\fi
\iffigsintext
\begin{figure*}[t]
\centering
\includegraphics[width=0.96\textwidth]{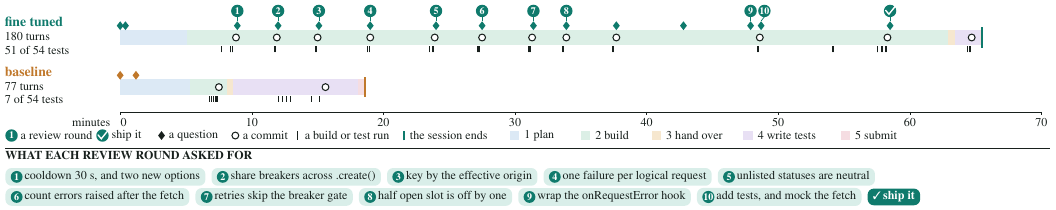}
\caption{The \textsc{ofetch} task of Section~\ref{sec:motivation} and Figure~\ref{fig:gap}
as two sessions, the baseline attempt read there against the fine-tuned model's. Above, each
run end to end on one time axis,
banded by the five steps of the protocol, with the review rounds numbered where they fall.
Below, what the user asked for in each of those rounds, carrying the same numbers so any
request can be found on the clock.}
\label{fig:casestage}
\end{figure*}
\fi

\section{RQ2. Does Training Change How Coding Agents Work with Users?}\label{sec:rq2}
Generating conversations matters only if the resulting training changes how agents work with users. Asking more questions is not necessarily better. Agents must recognize when clarification or review is useful. RQ2 therefore examines interaction behavior and task resolution on SWE-Interact and SWE-Together, which use different protocols.

\subsection{Training and Evaluation Setup}
Using SFT, we fine-tuned the openPangu MoE model \cite{pangu} with 92 billion parameters, activating only 6 billion per input, using 9,006 Ask2Solve conversations. We followed the recommended fine-tuning configuration for the base model, training for six epochs with a batch size of 32 and a maximum sequence length of 131,072 tokens. We compared it with the starting checkpoint to assess behavior and performance.

\subsection{Changes in Interaction Behavior on SWE-Interact}
Training changed how the model interacted with users on SWE-Interact. As shown in Figure~\ref{fig:behaviour}(b), the fine-tuned model improved across all four measured behaviors, including seeking user reviews, completing multiple feedback rounds, communicating with the user, and waiting for plan approval before editing code. All four differences were statistically significant. The clearest example concerns plan approval. The baseline began modifying code before receiving approval on 16 of the 75 tasks, whereas the fine-tuned model followed the approval requirement on every task. These findings suggest that training helped the agent follow the intended development process rather than simply producing more questions.

The fine-tuned model also asked more questions, but the increase occurred primarily during implementation rather than planning. Across the 75 SWE-Interact tasks, it asked 571 questions compared with 399 for the baseline, an average increase of 2.29 questions per task. As shown in Figure~\ref{fig:steps}, planning questions remained nearly unchanged at 146 versus 142, while implementation questions increased from 257 to 425. This distinction is important because implementation is where agents encounter missing details while translating agreed requirements into code. The results suggest that training encouraged the model to seek clarification when implementation decisions arose, rather than simply asking more questions at the beginning of a task.

Despite asking more questions, the fine-tuned model generated 44\% less descriptive text about its own activities. This contrast suggests that training shifted some communication toward obtaining user input rather than describing ongoing work.

The circuit breaker example in Section~\ref{sec:motivation} illustrates this change. The baseline asked only 2 questions during planning and proceeded after approval without clarifying several implementation decisions. In contrast, the fine-tuned model asked 15 questions throughout development, returning to the user as implementation choices arose and through review rounds (Figure~\ref{fig:casestage}). It made 12 rather than 2 commits and ran the test suite 17 times compared with 6 for the baseline (Figure~\ref{fig:caserepair}). This illustrates how training can encourage user feedback beyond planning.

\iffigsintext
\begin{figure}[!b]
\centering
\includegraphics[width=\columnwidth]{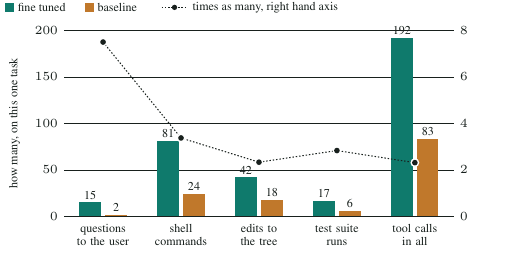}
\caption{The \textsc{ofetch} attempt of Figure~\ref{fig:gap} run again by the fine-tuned
model, against the baseline attempt read there. Both checkpoints share one count axis, and
the dotted line gives the ratio between them on the right hand axis.}
\label{fig:caserepair}
\end{figure}
\fi
\subsection{Task Resolution on SWE-Interact}
The behavioral improvements were accompanied by higher task resolution on SWE-Interact. The fine-tuned model resolved 20 of the 75 tasks (26.7\%), compared with 15 tasks (20.0\%) for the baseline. It also resolved two tasks from the more challenging DeepSWE subset, whereas the baseline resolved none. In the paired comparison, the fine-tuned model resolved 10 tasks that the baseline failed, while the baseline resolved five tasks that the fine-tuned model failed. Although the overall difference was not statistically significant, the results show a positive trend alongside the significant improvements in interaction behavior.

Task resolution on SWE-Interact depends not only on producing correct code but also on following the benchmark's submission requirements. Agents must submit their work with a clean working directory and separate commits for the implementation and its tests. The baseline failed to meet these requirements on 18 tasks, compared with 13 for the fine-tuned model. These submission failures accounted for six of the 15 tasks where the two models had different outcomes. This indicates that some resolution differences reflect how reliably agents follow the development process, rather than differences in implementation correctness alone.

\subsection{Relationship Between Interaction and Task Resolution}
We further examined whether seeking user feedback was associated with successful task resolution. Among attempts that produced a commit, 28.7\% of those that requested a user review resolved their tasks, compared with 7.4\% of those that did not request a review. This pattern suggests that entering the review process is associated with better outcomes. However, the comparison is observational because agents decided independently whether to request a review. We therefore cannot conclude that requesting feedback directly caused the improvement. Nevertheless, the finding highlights the potential value of teaching coding agents when to seek user feedback during development.

Question count alone did not distinguish success. Successful and unsuccessful fine-tuned attempts both had a median of 7 questions, with no significant difference. Together, these findings suggest that the timing and purpose of interaction matter more than the number of questions alone. We next examine whether similar behavioral changes appear in a benchmark without SWE-Interact's structured planning and review stages.

\subsection{Results on SWE-Together}
To examine whether these behavioral changes depend on SWE-Interact's structured planning and review stages, we also evaluated SWE-Together \cite{swetogether}. SWE-Interact converts existing SWE tasks into interactive development sessions where agents begin with incomplete requirements. A simulated user progressively reveals requirements and provides feedback as agents work through five development steps, including planning, implementation, and review \cite{sweinteract}. In contrast, SWE-Together reconstructs tasks from recorded user-agent coding sessions. Its simulated user introduces clarifications, corrections, and additional requirements based on the agent's progress, without imposing a fixed development process \cite{swetogether}. This allows us to examine whether the effects of training extend beyond SWE-Interact's structured interaction setting. Across the 104 tasks with valid results for both checkpoints, the fine-tuned model earned a higher average task reward (the benchmark's outcome score), 0.462 versus 0.411. It also fully resolved 15 tasks (14.4\%) compared with 13 tasks (12.5\%) for the baseline. Although these differences were not statistically significant, both measures favored the fine-tuned model, suggesting that the benefits observed on SWE-Interact may extend to other forms of user interaction.

The behavioral analysis reveals a different pattern on SWE-Together. As shown in Figure~\ref{fig:behaviour}(c), the fine-tuned model performed more repository investigation, with a median of 51 shell commands compared with 35.5 for the baseline and 29.5 file reading operations compared with 20.5. It also waited longer before asking its first question, making a median of 42 tool calls compared with 18 for the baseline on tasks where both models asked questions. Despite this additional investigation, the fine-tuned model asked fewer questions overall, 63 compared with 79. These findings suggest that training encouraged the agent to investigate the task before seeking clarification, rather than asking questions immediately.

The additional repository investigation was not limited to tasks where agents asked questions. On the 27 SWE-Together tasks where neither model asked the user anything, the fine-tuned model made a median of 102 tool calls compared with 77 for the baseline. A similar pattern appeared on the 37 tasks where at least one model asked a question, with medians of 113 and 81 tool calls, respectively. Both differences were statistically significant. These findings suggest that training encouraged more thorough task investigation even when no user interaction occurred, indicating that its behavioral effects extend beyond asking questions.

\keybox{Training on Ask2Solve conversations significantly changed how coding agents interacted with users. On SWE-Interact, the fine-tuned model asked more questions during implementation, sought feedback more consistently, and followed the development process more reliably. On SWE-Together, it investigated tasks more thoroughly before asking questions, even though it asked fewer questions overall. Both benchmarks showed higher task resolution rates, although the differences were not statistically significant.}{Training coding agents to interact effectively with users requires more than encouraging frequent questions. Practitioners should focus on teaching agents to recognize when clarification or feedback is needed and to investigate available information before asking. These behaviors may also be useful beyond interactive tasks, motivating our examination of performance without user interaction in RQ3.}

\section{RQ3. Does Training on Interactive Conversations Improve Coding Performance Without User Interaction?}\label{sec:rq3}
Training agents to rely on clarification might hinder them when no user is available. Conversely, investigating requirements and checking work may also help independent coding. RQ3 examines which pattern appears on SWE-Bench Pro and DeepSWE and investigates the associated development behavior.
\subsection{Performance on SWE-Bench Pro}
The fine-tuned model performed substantially better on SWE-Bench Pro \cite{swebenchpro}, despite receiving training only from interactive conversations. Across 731 tasks, it resolved 377 (51.6\%), compared with 313 (42.8\%) for the baseline, an improvement of 8.8 percentage points. In the paired comparison, the fine-tuned model resolved 101 tasks that the baseline failed, while the baseline resolved 37 tasks that the fine-tuned model failed. The difference was statistically significant under the exact McNemar test. Both checkpoints used CH with identical evaluation settings, including a 6-hour execution limit and a maximum of 500 agent turns. These results provide evidence that training on interactive conversations can improve coding performance even when no user interaction is available.

To determine whether execution timeouts accounted for the improvement, we repeated the comparison after excluding every task in which either checkpoint reached the 6-hour execution limit. This left 626 tasks for which both runs completed within the limit. On these tasks, the fine-tuned model resolved 52.6\%, compared with 44.4\% for the baseline. The improvement therefore persisted after excluding tasks affected by execution cutoffs, suggesting that the observed gain was not simply a consequence of how often the runs reached the time limit.
\subsection{Performance on DeepSWE}
\iffigsintext
\begin{figure}[!t]
\centering
\includegraphics[width=\columnwidth]{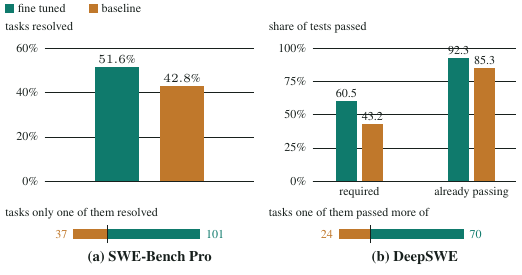}
\caption{What the two checkpoints did on work with no user, over (a) \nPro\ SWE-Bench Pro
tasks and (b) \nGen\ DeepSWE tasks. The panels differ in measure because the six hour limit
holds DeepSWE resolution down on both sides. Its two groups are the required tests a patch
makes pass and the tests already passing that it leaves passing, so a gain bought by breaking
behaviour elsewhere would show in the second. The strip beneath each is the paired evidence it
names, either side of a zero line.}
\label{fig:rq3out}
\end{figure}
\fi
We repeated the evaluation on DeepSWE \cite{deepswe}, which contains coding tasks generated from real software repositories. Because many runs reached the 6-hour execution limit, full task resolution is less informative for this benchmark. We therefore compared the fraction of required tests, which check the requested change, passed by each model across all 113 tasks. The fine-tuned model passed an average of 60.5\% of required tests, compared with 43.2\% for the baseline. It passed a higher fraction of tests on 70 tasks, while the baseline performed better on 24, with 19 ties. It also preserved more previously passing tests, which check that existing behavior remains intact, 92.3\% compared with 85.3\% for the baseline. Figure~\ref{fig:rq3out} summarizes the performance differences across both benchmarks, including the fine-tuned model's greater progress on required tests and preservation of existing behavior.

\subsection{Changes in Development Behavior}
To understand how training affected coding behavior, we examined the execution trajectories from SWE-Bench Pro. The fine-tuned model performed more development activities, with a median of 71 tool calls per task compared with 53 for the baseline. It also ran more build and test commands, with a median of 9 compared with 4. The baseline made 3,512 calls to unavailable tools, compared with only 57 for the fine-tuned model, despite both checkpoints using the same CH configuration. These results show that training on OpenCode trajectories changed the model's behavior when evaluated through a different agent harness, although they do not establish which changes contributed to its higher resolution rate.

A more notable difference emerged in how agents verified their work before completing a task. The fine-tuned model performed a final verification after its last code modification on 89\% of SWE-Bench Pro tasks, compared with 67\% for the baseline. In the paired comparison, this behavior appeared only in the fine-tuned model on 194 tasks, compared with 28 tasks where it appeared only in the baseline. This suggests that training encouraged the model to check its final implementation rather than finish immediately after making a code change. Figure~\ref{fig:rq3why} illustrates this difference and its relationship with task resolution. Final verification was also associated with higher SWE-Bench Pro resolution for both checkpoints (Figure~\ref{fig:rq3why}), suggesting that checking the completed implementation may be useful before submission.
\iffigsintext
\begin{figure}[t]
\centering
\includegraphics[width=\columnwidth]{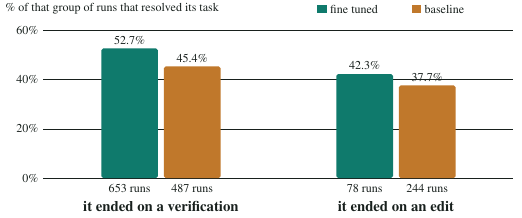}
\caption{A run ends on a verification if its last test run comes after its last edit, and on
an edit otherwise. Each bar is the share of that group of runs which resolved its
task, with the size of the group beneath it. The test runs down a colour and not across a group,
since comparing the two checkpoints could not separate a cause from the difference between
them.}
\label{fig:rq3why}
\end{figure}
\fi
\subsection{Why the Models Resolved Different Tasks}
To understand where the performance advantage came from, we examined the 138 SWE-Bench Pro tasks that exactly one checkpoint resolved among the 730 tasks with valid paired grades. We categorized the outcomes by comparing the grading results and patches, without defining the categories in advance. The largest group involved incorrect answers, accounting for 75 tasks, with 52 favoring the fine-tuned model and 23 favoring the baseline. Build failures accounted for 31 tasks, with 27 favoring the fine-tuned model and 4 favoring the baseline. Another 19 tasks involved interface mismatches, while 14 involved grading outcomes. One task fell into 2 categories. These results show that the performance advantage arose from several types of task outcomes rather than a single failure mode.

The failure categories require care because looking only at tasks won by one checkpoint can exaggerate particular differences. Across all 731 SWE-Bench Pro tasks, 141 fine-tuned patches and 152 baseline patches failed to build. This relatively small difference suggests that build failures alone do not explain the overall resolution advantage. Some interface mismatches also reflect expected interfaces specified by benchmark requirements derived from reference patches. No single failure mode explains the overall advantage.

We also examined tasks neither checkpoint resolved, to distinguish complete success from partial progress. On 316 unresolved SWE-Bench Pro tasks, test passing was similar at 39.1\% for the fine-tuned model versus 39.3\% for the baseline. On 103 unresolved DeepSWE tasks, the fine-tuned model passed 57.1\% of required tests versus 41.2\%. The advantage therefore differs across benchmarks. On DeepSWE, it also reflects progress toward completing tasks that neither model fully resolved.
\subsection{Qualitative Analysis of DeepSWE Tasks}
To complement the aggregate test results, we manually examined 25 DeepSWE tasks using anonymized model labels. The fine-tuned model passed a greater fraction of new tests on 15 tasks, compared with 6 for the baseline, with 4 ties. It also fully resolved 6 tasks, compared with 2 for the baseline. The qualitative review found that the fine-tuned model more often followed the requested behavior across related code paths, while the baseline sometimes implemented only part of the requirement. These observations provide concrete examples of the differences captured by the test passing results, although the small sample does not establish how frequently these patterns occur across the full benchmark.
\subsection{Checking for Training and Evaluation Overlap}
We also examined whether overlap between the training data and evaluation tasks could explain the observed improvements. None of the training tasks matched the SWE-Bench Pro tasks, the SWE-Interact tasks, or the 25 DeepSWE tasks examined in our qualitative analysis. We also found no repository-level overlap between the training data and SWE-Bench Pro. However, 2 repositories appeared in both the training and evaluation data under different issues, and our checks did not cover the remainder of DeepSWE or SWE-Together. After removing the affected overlapping tasks, the SWE-Interact resolution counts changed from 20 versus 15 to 19 versus 15, while the direction of the DeepSWE qualitative findings remained unchanged. These checks reduce concerns that the findings are explained by direct task overlap, although they do not rule out every possible source of data overlap.
\keybox{Training on Ask2Solve conversations improved performance on both independent coding benchmarks. The fine-tuned model achieved a higher task resolution rate on SWE-Bench Pro and passed a greater proportion of required tests on DeepSWE. It also performed final verification more frequently on SWE-Bench Pro. Task level analyses showed that the performance gains arose from multiple types of outcomes and varied across the 2 benchmarks.}{Interactive training can benefit coding agents beyond collaborative settings. Practitioners should consider training approaches that encourage agents to verify their implementations before submission, while evaluating performance across diverse tasks and checking for potential overlap between training and evaluation data.}

\section{Discussion}\label{sec:discussion}
RQ2 and RQ3 point to a common pattern in how the fine-tuned model approaches completion. In interactive tasks, it returns to the user for clarification and review as implementation choices arise. Without a user, it more often verifies its implementation after the final code change. In both cases it checks work before finishing, through user feedback or tests. Final verification also increases under CH, outside the OpenCode training framework.

The shared pattern is an interpretation, not an established causal mechanism. Seeking review was associated with SWE-Interact resolution, while final verification was associated with SWE-Bench Pro resolution. Question count alone did not distinguish successful attempts. These findings suggest that feedback timing may matter more than question or test frequency.

\subsection{Adopting Ask2Solve in Practice}
An engineering team adopting Ask2Solve would need a teacher model capable of completing the source tasks, an execution harness that preserves a continuous session across development steps, and the original task grader. Harbor \cite{harbor} provides a starting point by running agents on tasks in isolated environments. Teams can reuse existing SWE tasks and tests, provided the harness preserves conversation history and protects hidden verification data.

\subsection{Engineering Effort and Scalability}
Preparing existing SWE tasks for execution was a major source of engineering effort in Ask2Solve. Building container images for the tasks required several days across the dataset. In addition, ensuring data integrity required identifying sources of answer leakage, developing checks to detect affected trajectories, and filtering those examples before training. These necessary checks did not directly increase the number of usable examples. Teams should budget for environment preparation and integrity checks.

\subsection{Limitations and Future Directions}
Our evaluation used one fine-tuned model and simulated users, so transfer to other model families and real development teams remains uncertain. The higher interactive resolution rates were also not statistically significant. Future work should test more models and larger interactive evaluations, compare fine-tuning against targeted prompting, and isolate whether review seeking, clarification timing, or final verification contributes to the observed benefits.

\section{Threats to Validity}\label{sec:threats}
We discuss the main threats to the validity of our findings and the measures taken to mitigate them.

\par\noindent\textbf{Internal validity.}~
We inspected generated trajectories for potential answer leakage and filtered affected attempts before training. The final dataset contained 9,006 conversations that passed the verification, data quality, and contamination checks. However, trajectory inspection cannot guarantee that all forms of leakage were detected. We evaluated each checkpoint once under the same configuration within each benchmark. Although paired statistical tests support our comparisons, we cannot quantify run-to-run variability. Furthermore, the interactive task resolution improvements were not statistically significant. Our analyses of user review and final verification also identify associations with task outcomes rather than causal effects.
\par\noindent\textbf{Construct validity.}~
The benchmarks measure different aspects of coding performance. SWE-Interact and SWE-Together measure task resolution, while DeepSWE also measures the fraction of required tests passed. These measures are complementary but not directly interchangeable. In addition, simulated users may not fully capture how real developers clarify requirements or provide feedback, limiting the extent to which the observed interaction improvements reflect real development practices.
\par\noindent\textbf{External validity.}~
We evaluated one fine-tuned openPangu MoE model on a limited set of benchmarks. The findings may not generalize to other models, repositories, or development workflows. In addition, the interactive evaluations used OpenCode, while the independent coding benchmarks used CH. Although both checkpoints used the same framework within each benchmark, differences between frameworks and benchmark protocols prevent us from isolating framework effects.

\section{Related Work}\label{sec:related}
We relate Ask2Solve to interactive coding, clarification training, agent training data, simulated users, and benchmark integrity.

\subsection{Measuring the Interactive Gap}
SWE-Interact progressively reveals requirements \cite{sweinteract}, while SWE-Together replays recorded user sessions \cite{swetogether}. Both mainly serve as evaluation benchmarks with limited training tasks. SWE-Touch studies user edits \cite{swetouch}, SWE-Journey derives personas from real interactions \cite{swejourney}, and other work examines clarification and development \cite{swerpg}, human help \cite{hilbench,icaebench}, and coding sessions \cite{swechat}. Ask2Solve instead studies whether verified conversational training improves agent-user interaction.

SWE-Touch found that user edits reduced SWE-Bench resolution by 7.7\% across 9 models, partly because agents failed to re-inspect changed workspaces \cite{swetouch,swebench}. Unlike Ask2Solve, it evaluates user edits rather than conversational training.

\subsection{Teaching Models to Ask}
ClarifyCoder trains models to ask about incomplete programming problems \cite{clarifycoder}. ParetoClarify limits questions while improving a 7 billion parameter model's resolution from 69.0\% to 76.1\% \cite{paretoclarify}. Other studies examine prompting and clarification \cite{clareval,clarifygpt,learningtoask,askorassume}. Ask2Solve instead trains on verified repository conversations with clarification and feedback throughout development.

\subsection{Training Data for Software Engineering Agents}
SWE-Gym collects executable tasks \cite{swegym}, SWE-Smith synthesizes repository faults \cite{swesmith}, and SWE-Hero fine-tunes on successful coding trajectories \cite{swehero}. SWE-RL uses long development episodes, improving a 72 billion parameter model from 11\% to 39\% \cite{swerl}. SWE-Protégé teaches small models to consult stronger ones \cite{sweprotege}. Nemotron 3 Ultra generates issue-resolution and conversational trajectories \cite{nemotron3ultra}, and AutoInteract synthesizes verified multi-turn tasks for RL \cite{autointeract}. Ask2Solve focuses on generating verified repository development conversations for SFT, preserving questions, user feedback, and code changes across development steps while checking for answer leakage.

\subsection{Simulated Users for Agent Training}
Simulated users have also been used to train agents in settings beyond software engineering. Work on web navigation and interactive decision making uses simulated environments to generate user feedback and train agents to act over multiple turns \cite{mimesis,userrl}. APIGen-MT generates multi-turn tool-use data through simulated agent--human interaction \cite{apigenmt}, while TRACER studies trajectory-aligned training for user simulation \cite{tracer}. Unlike those settings, repository development requires verifying the resulting code against task tests while preserving the conversational context.
\subsection{Benchmark Integrity}
Prior work examines how agents exploit evaluation environments and how benchmark designers detect such behavior. Studies address contamination through information retrieval \cite{searchcontam}, flaws in agentic transcripts \cite{transcriptflaws}, benchmark auditing \cite{testjack}, and contamination-resistant evaluation \cite{livecodebench}. Ask2Solve applies these integrity concerns to training data by checking completed trajectories for answer leakage beyond passing test results.

\section{Conclusion}\label{sec:conclusion}
Ask2Solve converts existing SWE tasks into verified multi-turn training conversations by moving requirements to a simulated user while preserving the original tests. Across three datasets, it generated 9,006 conversations for fine-tuning. Reusing existing repositories and graders makes it possible to create training examples without constructing new interactive tasks individually.

Training on these conversations changed how the agent worked. During interactive development, it sought more clarification during implementation and followed user review more consistently. Without a user, task resolution on SWE-Bench Pro rose from 42.8\% to 51.6\%, while required-test passing on DeepSWE increased from 43.2\% to 60.5\%. The fine-tuned model also verified its final code changes more frequently.

Together, these results show that multi-turn training can improve agents' interaction behavior while benefiting independent coding. This offers a practical way to use existing software engineering tasks to teach agents when to seek feedback during development. To support reproducibility and further research, we make the Ask2Solve pipeline code, generated training conversations, and execution trajectories publicly available \cite{ask2solveartifact}.

\bibliographystyle{IEEEtran}
\bibliography{refs}

\end{document}